\documentclass[sigconf,nonacm]{acmart}
\setcopyright{none}
\hypersetup{keeppdfinfo}
\usepackage{balance}
\usepackage{tikz}
\usetikzlibrary{arrows.meta}
\definecolor{vdInk}{HTML}{16334D}
\definecolor{vdTeal}{HTML}{006D69}
\definecolor{vdRust}{HTML}{983F20}
\definecolor{vdRule}{HTML}{B1C2CC}
\usepackage{placeins}
\usepackage{amsmath}
\usepackage{mathtools}
\usepackage[ruled,linesnumbered,vlined]{algorithm2e}
\SetAlgoNlRelativeSize{-1}

\newcommand{\verdict}{\textsc{Verdict}}
\newcommand{\nop}[1]{}

\makeatletter
\AtEndPreamble{%
  \theoremstyle{acmdefinition}%
  \@ifundefined{problem}{\newtheorem{problem}[theorem]{Problem}}{}%
  \@ifundefined{remark}{\newtheorem{remark}[theorem]{Remark}}{}%
  \theoremstyle{acmplain}%
}
\makeatother

\title[VERDICT: Verification-based Diagnosis via Causal Topology]{VERDICT: Verification-based Diagnosis via Causal Topology for Multi-Agent Failure Attribution}
\author{Zhengan Zhao}
\orcid{0000-0001-8186-0931}
\affiliation{%
  \department{Department of Computer Science}
  \institution{University of Victoria}
  \city{Victoria}\state{BC}\country{Canada}}
\email{zhenganz@uvic.ca}

\author{Xia Wang}
\orcid{0000-0003-0674-3692}
\affiliation{%
  \department{Department of Computer Science}
  \institution{Vanderbilt University}
  \city{Nashville}\state{TN}\country{USA}}
\email{xia.wang@vanderbilt.edu}

\author{Kui Wu}
\orcid{0000-0002-2069-0032}
\affiliation{%
  \department{Department of Computer Science}
  \institution{University of Victoria}
  \city{Victoria}\state{BC}\country{Canada}}
\email{wkui@uvic.ca}

\author{Jaya Prakash Champati}
\orcid{0000-0002-5127-8497}
\affiliation{%
  \department{Department of Computer Science}
  \institution{University of Victoria}
  \city{Victoria}\state{BC}\country{Canada}}
\email{jpchampati@uvic.ca}

\author{Jonathan Sprinkle}
\orcid{0000-0003-4176-1212}
\affiliation{%
  \department{Department of Computer Science}
  \institution{Vanderbilt University}
  \city{Nashville}\state{TN}\country{USA}}
\email{jonathan.sprinkle@vanderbilt.edu}

\newcommand{\preprintstyle}{%
  \fancyhf{}%
  \renewcommand{\headrulewidth}{0.35pt}%
  \renewcommand{\footrulewidth}{0pt}%
  \fancyfoot[C]{\small\thepage}%
}
\fancypagestyle{verdictfirst}{%
  \preprintstyle
  \fancyhead[L]{\small\sffamily\bfseries\color{vdTeal}Author preprint}%
  \fancyhead[R]{\small\sffamily\color{vdInk}Accepted for publication in the Findings of AAMAS 2027}%
}
\fancypagestyle{verdictbody}{%
  \preprintstyle
  \fancyhead[L]{\small\sffamily\bfseries\color{vdInk}VERDICT}%
  \fancyhead[R]{\small\sffamily\color{vdInk}Zhao et al.}%
}

\begin{abstract}
Figuring out which agent caused a multi-agent system (MAS) to fail and exactly when it happened is still a major challenge. Current methods often ask a large language model (LLM) to review execution logs and identify the responsible agent. The log alone cannot tell us what would have happened if a specific agent had acted differently. We developed VERDICT (VERification-based DIagnosis via Causal Topology), a deterministic framework for structured counterfactual scoring. VERDICT extracts a structural causal model directly from the system's execution protocol, avoiding the need to learn the graph from data. The model defines what it means to change one agent's action at one step. VERDICT ranks logged actions using text similarity, recorded roles, and step order, with zero generative LLM calls. It neither executes alternative actions nor uses graph edges to rank them. Diagnostics inspired by Halpern--Pearl actual causality report score separation. Bootstrap intervals measure sensitivity to the choice of correction templates at the selected step. These diagnostics do not establish that an action caused the failure. On Who\&When, VERDICT achieves 64.1\% agent-level and 29.3\% exact-step accuracy using expected answers and annotated failure reasons. The three original prompting methods use different inputs and reach at most 53.2\% and 16.5\%, respectively. Replacing human reasons with rule-generated reasons yields 56.5\% and 25.5\%, respectively. Its top-five shortlist followed by a Qwen2.5-7B judge reaches 71.2\% and 40.2\% in the annotation-assisted setting. On 171 jointly completed traces, shortlisting reduces mean prompt length by 47\%.
\end{abstract}

\ccsdesc[500]{Computing methodologies~Multi-agent systems}

\keywords{Multi-agent systems; LLM agents; failure attribution; actual causality; structural causal models; debugging}

\begin{document}
\raggedbottom

\maketitle
\thispagestyle{verdictfirst}
\pagestyle{verdictbody}
\lefthyphenmin=2
\righthyphenmin=3

\section{Introduction}
\label{sec:intro}
LLM-powered multi-agent systems (MAS) are increasingly deployed in enterprise workflows, from autonomous coding assistants~\citep{hong2023metagpt} to complex web navigation~\citep{zhou2023webarena} and general-purpose task solving~\citep{mialon2023gaia}. When multiple cooperating agents fail to complete a task, identifying the responsible agent and the precise step at which the failure originated is essential for debugging and for building reliable agentic AI.

This problem poses a fundamental structural challenge that departs from traditional software engineering. In traditional systems, debugging is guided by observable error signals such as stack traces, exception logs, and assertion failures that pinpoint where execution deviated from its intended path. However, MAS often lack these localized faults. Each agent in a MAS typically operates on a partial view of the global task, constrained by its specific context window. Consequently, an agent may select an action that is locally rational yet globally incorrect. When multiple agents interact sequentially, locally plausible decisions can compound into an erroneous final outcome without triggering any functional error flags. Classical fault localization uses spectrum-based methods~\citep{jones2005empirical,abreu2007accuracy} or anomaly detection~\citep{chandola2009anomaly} to correlate failures with observable signals, but MAS logs often show only a sequence of ``completed'' statuses, offering no traditional evidence of where the logical divergence began.

Existing approaches to failure attribution treat it as an inference problem from execution logs. The original Who\&When benchmark methods~\citep{zhang2025agent} feed execution traces to a large language model (LLM), asking it to identify the responsible agent and decisive step from the text. Agent-level accuracy reaches $53.2\%$ (All-at-Once) and exact-step accuracy $16.5\%$ (Step-by-Step), reflecting the difficulty of attributing failure from text patterns alone. When prompted to predict what would have happened under an alternative action, LLMs may produce narratives that are internally coherent but do not correspond to the actual causal mechanism~\citep{zheng2023judging}. An alternative is to apply causal discovery algorithms that learn causal structure from execution traces. Such methods require additional data and identification assumptions. In one evaluated configuration, \citet{yu2025correct} report that a fine-tuned Qwen2.5-7B judge achieves $3.5\%$ exact-step accuracy.

We propose \verdict{}, a deterministic method for \emph{structured counterfactual scoring}. The key observation is that multi-agent execution already has a well-defined causal structure specified by the system architecture. The state $\rightarrow$ action $\rightarrow$ environment $\rightarrow$ next state chain follows directly from the turn-based execution protocol. \verdict{} reads this structure from the system's design specification and uses it to define the counterfactual target. Would changing one agent's action at one step have prevented the failure?

The execution log records only the actions taken. Within this framework, \verdict{} computes counterfactual scores using a deterministic, embedding-based approximation (Section~\ref{sec:phase2}). It compares each action with templated alternatives and combines recorded roles and temporal text signals with task-level diagnostic inputs, such as an expected output or a failure symptom when available. This setup matches regression tests and benchmarks that supply such references. We also evaluate attribution without either reference.

In this paper, ``verification'' means that the scaffold, scores, separation flag, template-resampling interval, and trace summary can be reconstructed from the same inputs, embedding model, numerical configuration, and seed. It does not establish that the attributed step caused the failure. The Halpern--Pearl conditions in Section~\ref{sec:phase3_blame} motivate the diagnostics. Our contributions are as follows.
\begin{itemize}
    \item \textbf{Architecture-extracted structural causal models.} We formalize multi-agent execution as an Architecture-Extracted Structural Causal Model (AE-SCM) and show how its dependency scaffold follows from the execution protocol. The scaffold defines the ideal intervention target; the implemented ranker uses recorded action text, actor names and roles, and temporal order.

    \item \textbf{Heuristic diagnostics.} Motivated by Halpern--Pearl actual causality~\citep{halpern2015modification}, we report score separation, a deterministic tie rule, and sensitivity to template resampling. The score landscape and deterministic trace summary expose the computation for inspection.

    \item \textbf{Zero-LLM-call attribution and shortlist-based diagnosis.} We evaluate \verdict{} against semantic controls and LLM judges on Who\&When, and show that its shortlist reduces a subsequent judge's prompt length by $47\%$ on completed pairs with identical reference information.
\end{itemize}

\section{Related Work}
\label{sec:related}
Our comparisons cover methods that emit $(\text{agent},\text{step})$ predictions on the same evaluation surface: the three Who\&When LLM-judge regimes~\citep{zhang2025agent}, A2P scaffolding~\citep{west2025a2p}, FAMAS~\citep{ge2025famas}, and local Qwen2.5-7B judges; published comparisons are descriptive because inputs and evaluation protocols differ. Recent SDBL~\citep{sun2026sdbl} and RAFFLES~\citep{zhu2026raffles} also report agent-and-step attribution on Who\&When but, like A2P, rely on multi-stage LLM reasoning over every trace. Adjacent families are methodologically related but evaluation-incompatible: process reward models score single-agent reasoning steps and require step-label training sets and a different evaluation protocol~\citep{lightman2023verify}; spectrum-based fault localization needs coverage spectra from pass/fail test suites, absent from agent logs~\citep{jones2005empirical,wong2016survey}; microservice root-cause analysis consumes time-series metrics, not natural-language messages~\citep{li2022circa}; and MAST provides trace-level failure taxonomies rather than per-step labels~\citep{cemri2025multi}. Classical model-based and cooperative diagnosis, including diagnosis of composite web services~\citep{ardissono2005cooperative}, anticipates our setting of distributed components jointly failing a task, but presupposes formal component behavior models that are not executable from the available LLM logs; \verdict{} substitutes an architecture-derived scaffold plus semantic scoring for those models. Pearl's SCMs and Halpern--Pearl actual causality~\citep{pearl2009causality,halpern2015modification} are the theoretical foundation, not competitors.

\section{Problem Formulation}
\label{sec:problem}

\begin{figure*}[t]
\centering
\includegraphics[width=\textwidth]{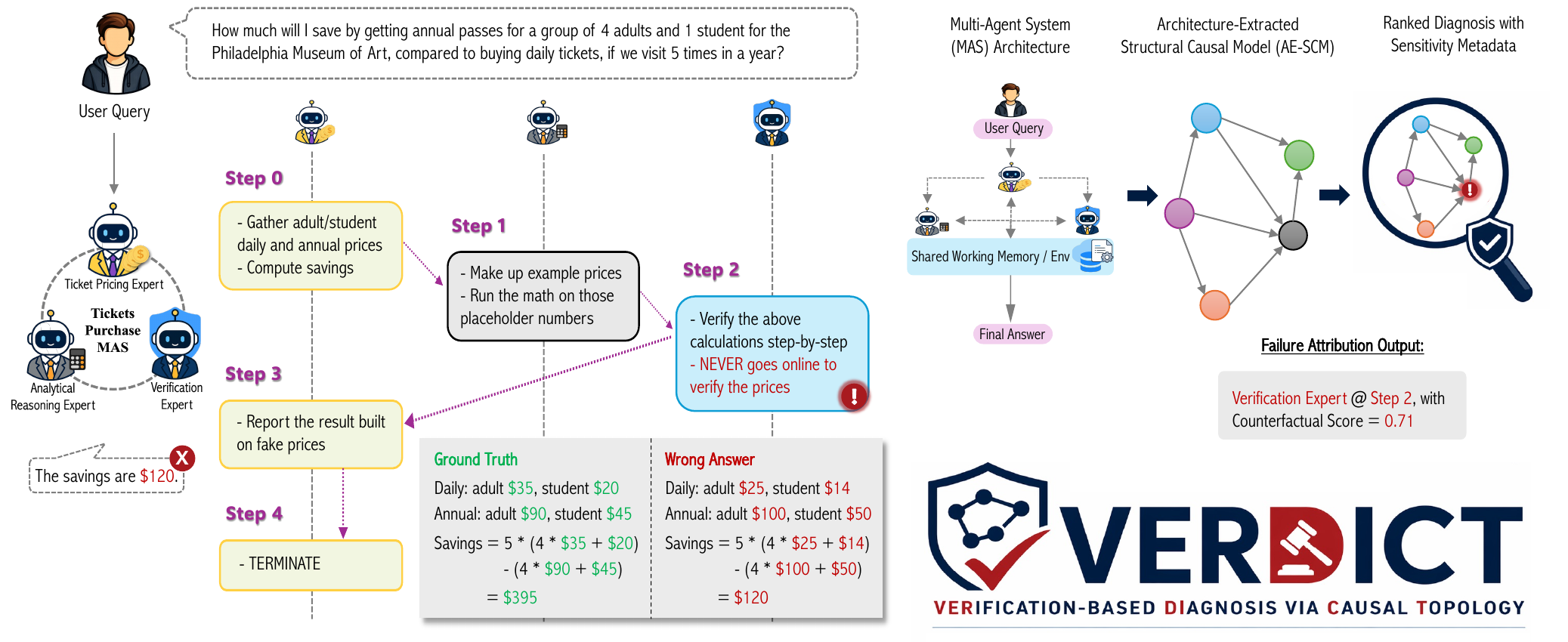}
\caption{A ticket-pricing failure. For five visits, the assumed prices give group costs of \$570 for daily tickets and \$450 for annual passes. The reference prices give \$800 and \$405, respectively. The arithmetic is correct for the assumed prices, so checking the calculation alone misses the error. The highlighted step and score ($0.71$) illustrate a possible diagnosis. The example is separate from the benchmark results.}
\Description{The pricing expert fails to retrieve prices. The analyst uses placeholders and the verifier checks only the arithmetic. For five visits the reported savings are 120 dollars, compared with 395 dollars at the reference prices. The diagram maps the three agents to a causal graph and highlights the verification expert at step 2.}
\label{fig:concept}
\end{figure*}

Consider the example in Figure~\ref{fig:concept}. A ticket-purchasing system compares annual passes with daily tickets at the Philadelphia Museum of Art and returns savings of \$120 against a reference of \$395. Three steps are plausible culprits. One agent fails to retrieve prices, a second computes savings with invented values, and a third audits the arithmetic without ever checking the prices. No intermediate error signal distinguishes them.

\subsection{Multi-Agent Execution Model}

Many LLM MAS, including MetaGPT~\citep{hong2023metagpt}, CAMEL~\citep{li2023camel}, ReAct~\citep{yao2022react}, and WebArena~\citep{zhou2023webarena}, expose a turn-based execution trace in which agents observe state, act, and update a shared environment. We model such a system as
\begin{equation}
    \mathcal{A} \;=\; \bigl\langle\, \mathcal{N},\; \mathcal{S},\;
    \mathcal{E},\; \mathcal{C},\; \phi \,\bigr\rangle,
    \label{eq:mas_tuple}
\end{equation}
where $\mathcal{N}=\{1,\ldots,n\}$ is the agent set, $\mathcal{S}=\prod_{i\in\mathcal{N}}\mathcal{S}^i$ the joint state space, $\mathcal{E}$ the shared environment, $\mathcal{C}\in\{0,1\}^{n\times n}$ the communication matrix ($\mathcal{C}_{ij}=1$ iff agent $j$ receives information from agent $i$), and $\phi:\{0,\ldots,T-1\}\to\mathcal{N}$ the scheduler selecting the single active agent at each step. The outcome is $Y\in\{0,1\}$, with $0$ denoting success and $1$ denoting failure. Because $\mathcal{C}$ and $\phi$ come from the MAS design, they can be converted directly into the AE-SCM in Section~\ref{sec:phase1}.

Lowercase symbols denote realized values of the corresponding SCM variables. We write $s_t=(s_t^1,\ldots,s_t^n)$ for the joint state, where $s_t^i$ is the message and prompt history visible to agent $i$ at step $t$ (its context window), $a_t$ for the action (message, tool call, or code output) taken by agent $\phi(t)$, and $e_t$ for the environment response. A trajectory of length $T$ is
\begin{equation}
    \tau \;=\; \bigl( s_0,\, a_0,\, e_0,\, s_1,\, a_1,\, e_1,\, \ldots,\, s_{T-1},\, a_{T-1},\, e_{T-1},\, s_T,\, y \bigr),
    \label{eq:trajectory}
\end{equation}
where $y\in\{0,1\}$ is the realized outcome. Failure attribution is constrained to this trace and the architecture in Eq.~\eqref{eq:mas_tuple}. The core difficulty is local observability: at step $t$, the active agent $\phi(t)$ chooses action $a_t$ using only its local context $s_t^{\phi(t)}$, so an action that appears reasonable locally may still lead to global failure.

\subsection{Decisive Error}
\label{sec:decisive_error}

In Pearl's structural causal model (SCM) framework~\citep{pearl2009causality}, counterfactual reasoning proceeds in three steps. We infer the exogenous context from the observed trace, replace the equation for one action, and predict the outcome under the modified equations. The log alone does not identify the context or supply executable mechanisms. We therefore distinguish the ideal intervention from the score used to rank actions.

\paragraph{Counterfactual notation} Uppercase $A_t$ is the action random variable, lowercase $a_t$ its realized value in $\tau$. The intervention $\mathrm{do}(A_t := \tilde{a}_t)$ holds the realized exogenous context and pre-$t$ history fixed, sets $A_t{=}\tilde{a}_t$, and regenerates post-$t$ variables via the structural equations of Section~\ref{sec:phase1}; $\tau^{\,\mathrm{do}(A_t := \tilde{a}_t)}$ denotes the counterfactual trajectory and $y(\tau)$ its outcome.

\begin{definition}[Decisive Error]
\label{def:decisive_error}
Given a failed trajectory $\tau$ with outcome $y(\tau) = 1$, a tuple $(i,t,a_t)$, where agent $i=\phi(t)$ takes action $a_t$ at step $t$, is a \textbf{decisive error} if there exists an admissible alternative action $\tilde a_t \neq a_t$ such that the counterfactual trajectory would have succeeded:
\begin{equation}
    y\bigl(\tau^{\,\mathrm{do}(A_t := \tilde{a}_t)}\bigr) = 0.
    \label{eq:ideal_decisive_error}
\end{equation}
\end{definition}

Since LLM logs cannot execute arbitrary $\tilde a_t$, \verdict{} estimates this target using a deterministic \emph{composite counterfactual score} $\mathrm{cf}(t)$ over every step of the trace, computed from semantic comparisons between $a_t$ and templated corrected actions (Section~\ref{sec:phase2}). The highest-scoring step is the reported candidate; no alternative action is executed.

\begin{definition}[Primary Decisive Error Estimate]
\label{def:primarydecisive_error}
Let $\mathrm{cf}(t)$ be the composite counterfactual score of Section~\ref{sec:phase2}. \verdict{} selects $t^*=\min\{t:\mathrm{cf}(t)>\max_{t'}\mathrm{cf}(t')-10^{-6}\}$, resolving numerical ties by temporal precedence; the attributed agent is $\phi(t^*)$.
\end{definition}

\begin{problem}[Failure Attribution]
\label{prob:attribution}
Given a failed trajectory $\tau$ with $y(\tau)=1$, output four diagnostic objects: the attributed pair $(t^*,\phi(t^*))$, the ranked score landscape $\{\mathrm{cf}(t)\}_{t=0}^{T-1}$ over all candidate steps, a peak-to-median contrast flag, and a template-resampling interval conditional on the selected step.
\end{problem}

\begin{remark}
\verdict{} does not assume uniqueness of decisive errors; it selects a primary candidate by score ranking with temporal tie-breaking. States and environment variables may also be causes in an executable SCM. We restrict the search to logged actions because the target output is an agent--step pair; environment variables describe dependencies but do not enter the evaluated score.
\end{remark}

\paragraph{Scope} The ideal causal target assumes four conditions. \textit{(S1) Turn-based scheduling.} Each step has one attributable active agent. Fully concurrent execution is out of scope. \textit{(S2) Known communication topology.} $\mathcal{C}$, or a per-trace template, is available at design time, which lets us extract the scaffold directly. \textit{(S3) Observable message trace.} Every $a_t$ and $e_t$ is logged with enough fidelity to embed. \textit{(S4) Point-localizable failure.} At least one decisive error exists. Missing capabilities and systemic workflow defects~\citep{cemri2025multi} can violate (S4). Magentic-One and MetaGPT supply fixed architectures and CaptainAgent a topology template. The ranker can return a candidate even when no single action could have prevented the failure.

\section{\texorpdfstring{\verdict{}}{VERDICT} Methodology}
\label{sec:methodology}

\begin{figure*}[t]
\centering
\includegraphics[width=\textwidth]{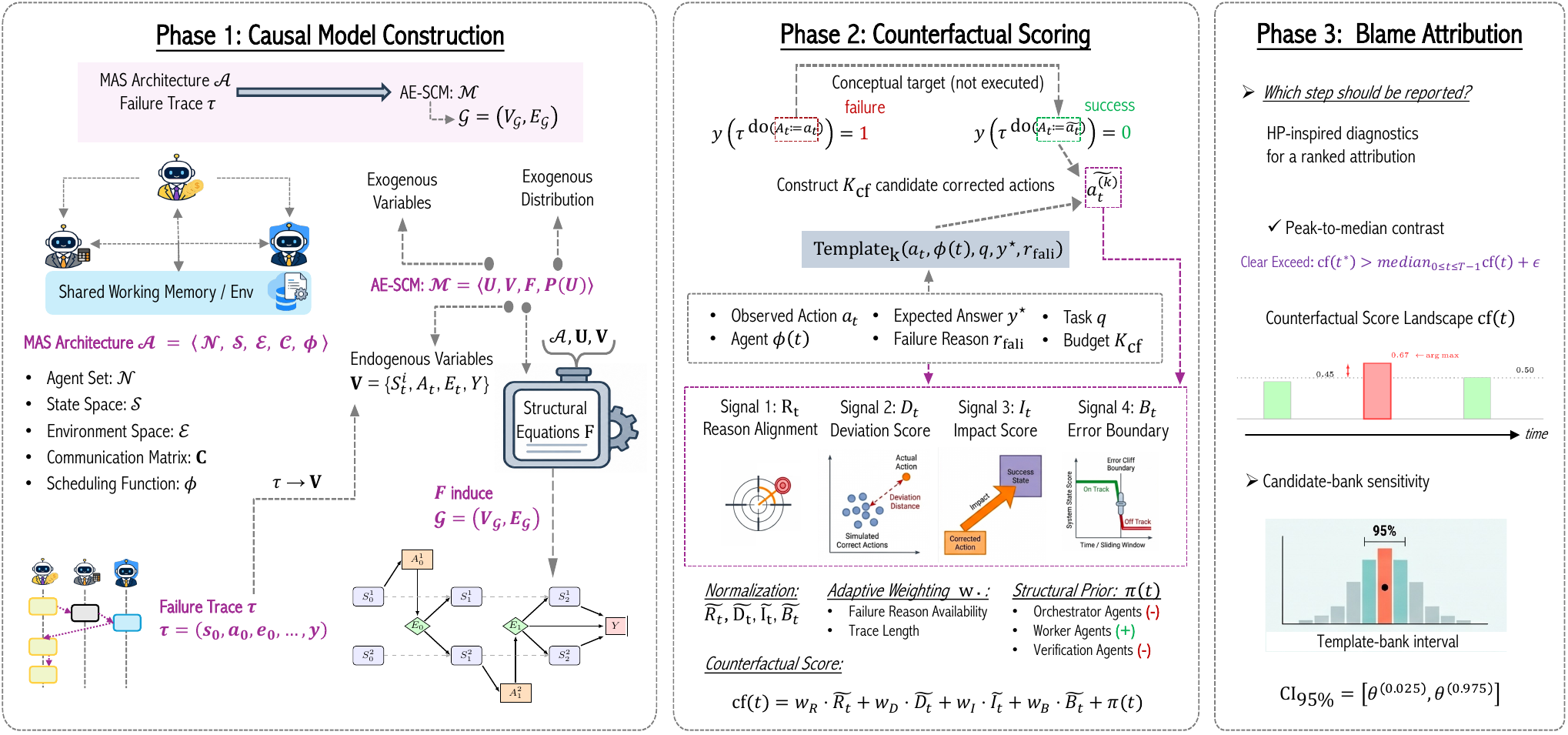}
\caption{The AE-SCM defines the intervention. The ranker reads the trace and available references, and the diagnostics describe the selected step. Only the second phase computes scores. It weights the four rank-normalized signals, adds the role prior, and clips the result to $[0,1]$. The third phase breaks ties in favor of the earliest step and reports its agent.}
\Description{The model defines which action could change. Four semantic signals and a role prior rank actions without graph edges or resimulation. The highest-ranked step and its sensitivity to the candidate bank are reported. The plots show the score relative to the upper median and the interval obtained by resampling templates.}
\label{fig:verdict_pipeline}
\end{figure*}

Exact counterfactual resimulation is unavailable from a single execution log. \verdict{} therefore turns the ideal target into a computable three-phase pipeline, as shown in Figure~\ref{fig:verdict_pipeline}.

\subsection{Causal Model Construction}
\label{sec:phase1}

We describe the agent set, communication matrix, and scheduling rule through the following conceptual causal model.

\begin{definition}[Architecture-Extracted SCM (AE-SCM)]
\label{def:ae_scm}
Given a multi-agent system $\mathcal{A} = \langle \mathcal{N}, \mathcal{S}, \mathcal{E}, \mathcal{C}, \phi \rangle$ and a trajectory $\tau$ of length $T$, the AE-SCM is a tuple $\mathcal{M} = \langle \mathbf{U}, \mathbf{V}, \mathbf{F}, P(\mathbf{U}) \rangle$ where:

\textbf{Exogenous variables.} $\mathbf{U} = \{U_0\} \cup \{U_t^A, U_t^E : 0 \le t \le T-1\}$, where $U_0$ encodes the task specification and initial user intent, $U_t^A$ captures LLM stochasticity at step $t$, and $U_t^E$ represents environmental noise (API latency, network conditions) at step $t$.

\textbf{Endogenous variables.} $\mathbf{V} = \{S_t^i : 0 \le t \le T,\, i \in \mathcal{N}\} \cup \{A_t, E_t : 0 \le t \le T{-}1\} \cup \{Y\}$, where $S_t^i$ is the message and prompt history visible to agent $i$ at step $t$ (its context window), $A_t$ is the action taken by the scheduled agent $\phi(t)$, $E_t$ is the environment response, and $Y \in \{0,1\}$ is the binary task outcome from Section~\ref{sec:problem}.

\textbf{Structural equations} $\mathbf{F}$:
\begin{align}
    S_0^i &= f_{\text{init}}(U_0,\, i) \label{eq:init} \\
    A_t &= f_A\bigl(S_t^{\phi(t)},\, U_t^A\bigr) \label{eq:action}\\
    E_t &= f_E\bigl(A_t,\, E_{t-1},\, U_t^E\bigr) \label{eq:env}\\
    S_{t+1}^i &= f_S\bigl(S_t^i,\, A_t,\, E_t,\, \mathcal{C}_{\phi(t),i},\, \mathbf{1}[i = \phi(t)]\bigr) \label{eq:state}\\
    Y &= f_Y\bigl(\{S_T^i\}_{i \in \mathcal{N}},\, E_{T-1},\, U_0\bigr) \label{eq:outcome}
\end{align}

Eqs.~\eqref{eq:init}--\eqref{eq:outcome} identify the variables downstream of an intervention on $A_t$, with $E_{-1}\equiv e_{\text{init}}$. Eq.~\eqref{eq:action} is the intervention target in Definition~\ref{def:decisive_error}. The functions $f_{\text{init}}, f_A, f_E, f_S,$ and $f_Y$ need not admit closed forms. They denote the update rules realized by the LLM agents and the environment, while the SCM fixes which variables each function reads and writes. The ideal intervention changes an action while keeping the realized exogenous context fixed. The ranker does not execute these mechanisms. The variables $E_t$ and $U_t^E$ represent environmental effects such as tool latency but do not enter Eq.~\eqref{eq:composite}.

\textbf{Exogenous distribution.} $P(\mathbf{U})$ is a prior over the exogenous noise.
\end{definition}

\paragraph{Induced causal graph} The structural equations $\mathbf{F}$ induce a causal topology $\mathcal{G}=(V_{\mathcal{G}},E_{\mathcal{G}})$. We set $V_{\mathcal{G}}=\mathbf{V}$ and add an edge from each endogenous parent variable to the variable it directly determines in Eqs.~\eqref{eq:init}--\eqref{eq:outcome}. Because all dependencies follow the time-unrolled order, $\mathcal{G}$ is a directed acyclic graph derived directly from $\mathbf{F}$. In the evaluated implementation, the graph is a descriptive scaffold. The score reads only the recorded actor names and roles, action texts and their order, and task references. Neither the ranker nor the trace summary uses graph edges, $\mathcal{C}$, structural mechanisms, or $P(\mathbf{U})$. A code-path audit and $14$ graph perturbations with a deterministic stand-in encoder left all $184$ predictions unchanged. An incorrect edge list alone cannot change the ranking, but incorrect actor metadata can.

\begin{figure}[t]
\centering
\includegraphics[width=0.99\linewidth]{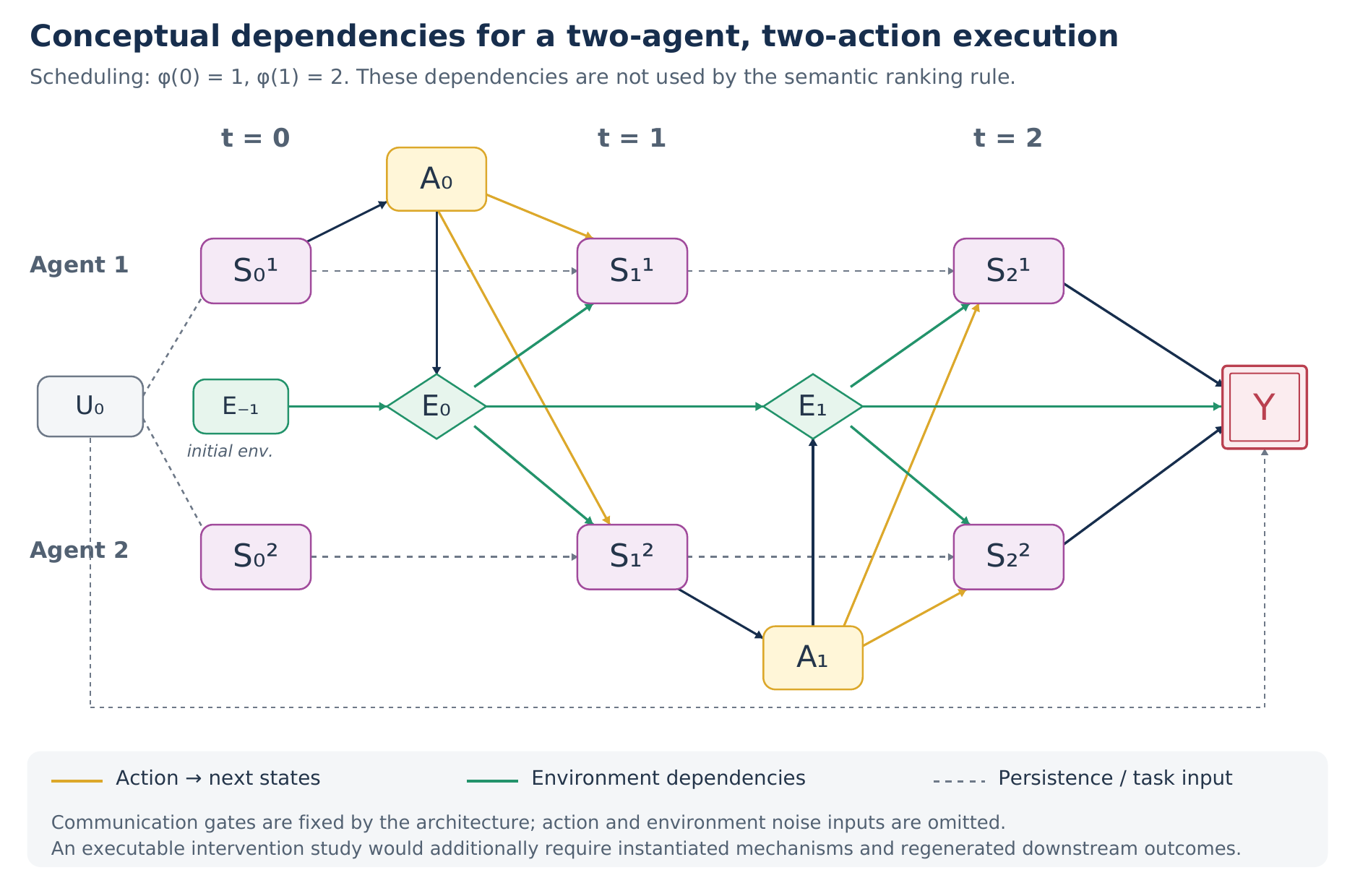}
\caption{Toy AE-SCM for a two-agent, two-action trace with $\phi(0)=1$, $\phi(1)=2$: states $S_t^i$ (purple), actions $A_t$ (gold), environment $E_t$ (green; $E_{-1}$ initial), task input $U_0$, and outcome $Y$. Gold arrows follow Eq.~\eqref{eq:state}, green arrows Eqs.~\eqref{eq:env}--\eqref{eq:outcome}, dashed arrows state persistence and Eq.~\eqref{eq:init}; noise nodes $U^A_t,U^E_t$ are omitted.}
\Description{A time-unrolled graph with two agent rows and three time columns. Actions A0 and A1 feed the environment and the next states of both agents; environment nodes feed next states and the outcome Y; dashed lines show state persistence and the task input U0.}
\label{fig:ae_scm_toy}
\end{figure}

\paragraph{Architecture specification tiers}
\label{sec:phase1_tiers}
We distinguish two specification patterns: \textit{(i) Fully-specified architectures}, where roles and topology are fixed at design time (e.g., Magentic-One~\citep{fourney2024magentic}, MetaGPT~\citep{hong2023metagpt}) and the AE-SCM is built once; and \textit{(ii) Topology-template architectures}, where topology is design-time but agents are instantiated per trace from its metadata (e.g., CaptainAgent~\citep{song2024captainagent}). Figure~\ref{fig:ae_scm_toy} shows a toy two-agent, two-action example; the implemented $O(nT)$ pass creates a record of agents, steps, and dependency edges, without instantiating executable structural functions.

\subsection{Counterfactual Scoring}
\label{sec:phase2}

Phase 2 uses text similarity to estimate how closely a proposed correction addresses the failure. For each step $t$, \verdict{} compares the observed action $a_t$ against a candidate set $\widetilde{\mathcal{A}}_t=\{\tilde a_t^{(k)}\}_{k=1}^{K_{\text{cf}}}$ and assigns a composite score $\mathrm{cf}(t)$ that combines four signals: alignment with the failure reason, deviation from corrected alternatives, alignment of candidate text with a composite reference, and on/off-track transition. Throughout, $y^\star$ denotes the expected-answer text (not the outcome variable $Y$). The reference $g$ concatenates ``Correct answer: $y^\star$'', ``The correct approach avoids: $r_{\mathrm{fail}}$'', and ``Task: $q$'', using the first $200$ task characters and omitting unavailable fields. All embedding inputs are truncated to $512$ characters.

\paragraph{Counterfactual candidate construction} For each observed action $a_t$, \verdict{} constructs $K_{\text{cf}}$ candidates via fixed string templates over the task description $q$, the expected answer $y^\star$, the failure-reason string $r_{\mathrm{fail}}$, the scheduled agent $\phi(t)$ (rendered as its trace-recorded name), and $a_t$:
\begin{equation}
    \tilde a_t^{(k)}
    =
    \mathrm{Template}_k\bigl(a_t, \phi(t), q,
    y^\star, r_{\mathrm{fail}}\bigr),
    \qquad k=1,\ldots,K_{\text{cf}}.
    \label{eq:cand_set}
\end{equation}
Algorithm~\ref{alg:candidates} gives the exact templates. In priority order, corrections target $y^\star$, $r_{\mathrm{fail}}$, and $q$ (two answer templates, two reason templates, and one task template). Deterministic rewrites of $a_t$ fill the remaining slots up to $K_{\text{cf}}$. The main configuration uses $q$, $y^\star$, and $r_{\mathrm{fail}}$, matching regression-test and benchmark debugging settings. The set $\widetilde{\mathcal{A}}_t$ provides deterministic semantic proxies for the unknown successful alternative $\tilde a_t$ of Definition~\ref{def:decisive_error}. The same inputs always produce the same candidates. Fixed wording controls variation across agents and steps and avoids the cost and sampling variance of an LLM-based repair generator.

\begin{algorithm}[t]
\footnotesize
\DontPrintSemicolon
\KwIn{Observed action $a_t$, scheduled agent $\phi(t)$, task $q$, expected answer $y^\star$, failure reason $r_{\mathrm{fail}}$, budget $K_{\text{cf}}$}
\KwOut{Candidate set $\widetilde{\mathcal{A}}_t$}
$C \leftarrow [\,]$\;
\If{$y^\star$ is available}{
  add ``$\phi(t)$ correctly produces: $y^\star$'' to $C$\;
  add ``Correct response leading to: $y^\star$'' to $C$\;
}
\If{$r_{\mathrm{fail}}$ is available}{
  add ``$\phi(t)$ avoids:  $r_{\mathrm{fail}}$. Correctly handles the task.'' to $C$\;
  add ``Instead of: $r_{\mathrm{fail}}$, the correct action succeeds'' to $C$\;
}
\If{$q$ is available}{
  add ``$\phi(t)$ correctly executes: first $200$ characters of $q$'' to $C$\;
}
\While{$|C| < K_{\text{cf}}$}{
  $i\leftarrow |C|$; $p\leftarrow$ first $\min(2i,30)$ words of $a_t$\;
  $b\leftarrow y^\star$, else $r_{\mathrm{fail}}$, else first $100$ characters of $q$, else ``correct action''\;
  add ``$p$ $\to$ correctly leads to $b$'' to $C$\;
}
\Return first $K_{\text{cf}}$ candidates in $C$\;
\caption{Deterministic construction of semantic counterfactual candidates (Eq.~\eqref{eq:cand_set}).}
\label{alg:candidates}
\end{algorithm}

\paragraph{Composite counterfactual scoring}
\verdict{} approximates the unobservable counterfactual via four semantic signals over the sentence-embedding map $\mathrm{emb}(\cdot)$ (\texttt{all-MiniLM-L6-v2}~\citep{reimers2019sentence}). The \emph{automatic-reason} variant generates a surrogate from the task, trace, expected answer, and system type (Algorithm~\ref{alg:auto}). The rules use no annotated agent, step, or reason.\footnote{Core implementation and exact rules in \texttt{src/smart\_reason.py}, revision \texttt{75e59c7}: \url{https://github.com/AbDr2obJ/VERDICT}.} If no reason is supplied or generated, raw $R_t$ and $B_t$ are zero, while their normalized values are $0.5$.

\begin{algorithm}[t]
\footnotesize
\DontPrintSemicolon
\KwIn{Task $q$, ordered steps, expected answer $y^\star$, system type}
\KwOut{Automatic failure reason $r_{\mathrm{fail}}$}
\If{no steps or no $y^\star$}{\Return a generic failure message\;}
Read backward for the last answer, result, or code output. Fall back to the last substantive message\;
$C\gets [\,]$\;
\ForEach{step in order, if an output was found}{
  Skip orchestrator thoughts and delegations, verifiers, task boilerplate, and messages shorter than $30$ characters\;
  For each match, store a snippet and priority in $C$:
  (1) code output with numbers disjoint from $y^\star$,
  (2) fabrication cues, (3) runtime errors,
  (4) claims from memory\;
}
\If{$C$ is empty and an output was found}{
  Find the earliest eligible step containing an unmatched output number or enough unmatched words (one for up to three such words, two otherwise)\;
  Add available snippets from that step, its predecessor, then its successor, skipping orchestrators, verifiers, and boilerplate\;
}
\eIf{$C$ is nonempty}{
  Sort stably by priority. Combine the first snippet, its error description, an optional second snippet, and the first $60$ characters of $y^\star$\;
}{
  Combine the output discrepancy, first error pattern, and first system-specific cue (planning or verification failure) when available. Fall back to $y^\star$ and the start of $q$\;
}
\Return the first $500$ characters of the reason\;
\caption{Generating a failure reason.}
\label{alg:auto}
\end{algorithm}

\textbf{Signal 1: Reason Alignment} ($R_t$). This signal asks whether the observed action at step $t$ semantically matches the stated or automatically generated failure reason:
\begin{equation}
    R_t =
    \begin{cases}
    \cos\bigl(\mathrm{emb}(a_t),\, \mathrm{emb}(r_{\mathrm{fail}})\bigr),
    & \text{if } r_{\mathrm{fail}} \text{ is available},\\
    0, & \text{otherwise}.
    \end{cases}
    \label{eq:reason}
\end{equation}
High $R_t$ indicates the action text resembles the failure symptom.

\textbf{Signal 2: Deviation Score} ($D_t$). This signal asks how far the observed action is from the deterministic corrected actions in $\widetilde{\mathcal{A}}_t$:
\begin{equation}
    D_t = 1 - \frac{1}{K_{\text{cf}}} \sum_{k=1}^{K_{\text{cf}}}
    \cos\bigl(\mathrm{emb}(a_t),\, \mathrm{emb}(\tilde{a}_t^{(k)})\bigr).
    \label{eq:deviation}
\end{equation}
A high $D_t$ marks a step where observed behavior diverges from candidate templates in $\widetilde{\mathcal{A}}_t$.

\textbf{Signal 3: Impact Score} ($I_t$). This signal measures alignment between candidate text and the composite reference:
\begin{equation}
    I_t = \frac{1}{K_{\text{cf}}} \sum_{k=1}^{K_{\text{cf}}}
    \cos\bigl(\mathrm{emb}(\tilde{a}_t^{(k)}),\, \mathrm{emb}(g)\bigr).
    \label{eq:impact}
\end{equation}
This measures candidate-reference alignment; it does not evaluate the outcome of executing an action.

\textbf{Signal 4: Error Boundary} ($B_t$). Whether $t$ lies near a low-to-high failure-alignment transition. With the windowed mean $\overline{R}_{[\ell,u]} = \tfrac{1}{u-\ell+1}\sum_{j=\ell}^{u}R_j$, half-window $w{=}\max(5,\lfloor T/6 \rfloor)$, and trace-clipped endpoints $\ell_t^-{=}\max(0,t{-}w)$, $u_t^+{=}\min(T{-}1,t{+}w)$, define
\begin{equation}
    B_t = \overline{R}_{[t, u_t^+]} - \overline{R}_{[\ell_t^-, t-1]}.
    \label{eq:boundary}
\end{equation}
An empty upstream window has mean zero. A large positive $B_t$ marks a rise in failure-reason similarity.

\paragraph{Counterfactual score aggregation} The four raw signals are rank-normalized within the trace: $\tilde{x}_t=(\mathrm{rank}(x_t)-1)/(T-1)$, using one-based average ranks for ties and $0.5$ for $T=1$. They are combined with the weight schedule in Table~\ref{tab:adaptive_weights}:
\begin{equation}
    \mathrm{cf}(t)=\operatorname{clip}_{[0,1]}\!\left(
      \sum_{X\in\{R,D,I,B\}}w_X\tilde{X}_t+\pi(t)\right).
    \label{eq:composite}
\end{equation}
The additive prior $\pi(t)$ uses the recorded actor name and role. Orchestrator thoughts, delegations, and other steps receive $-0.10$, $-0.05$, and $-0.04$; these become $0$, $+0.02$, and $+0.02$ when the reason names the orchestrator. WebSurfer, Coder, FileSurfer, and ComputerTerminal receive $+0.05$ (or $0$ when the reason names the orchestrator). Other names containing ``verif'' or ``valid'' receive $-0.03$; all others receive $0$. These hand-set rules and weights were developed on Who\&When and frozen for the reported comparisons.

\subsection{Blame Attribution}
\label{sec:phase3_blame}

Phase~3 answers two questions. Which step should be reported, and how do its template outcomes vary under resampling? It produces separation and parsimony diagnostics, a template-resampling interval, and a deterministic trace summary.

\paragraph{HP-inspired diagnostics} The Halpern--Pearl (HP) definition of actual causality~\citep{halpern2015modification} requires actual occurrence (AC1), counterfactual dependence under a contingency (AC2), and minimality (AC3) for $\{A_t{=}a_t\}$ to cause $\{Y{=}1\}$. We take the \emph{modified} HP definition as our reference point because it fixes contingencies at their observed values. This is natural when diagnosing a failure from a single recorded trace. Probabilistic actual causality~\citep{fentonglynn2017} would additionally require intervention probabilities. Without executable mechanisms we cannot test counterfactual dependence. \verdict{} therefore uses these conditions to motivate the following heuristics.

\textbf{Occurrence.} Both $\{A_t{=}a_t\}$ and $\{Y{=}1\}$ hold by construction, since \verdict{} only processes failed traces.

\textbf{Separation diagnostic (AC2-inspired).} AC2 asks for a witness set $\mathbf{W}\subseteq\mathbf{V}\setminus\{A_t,Y\}$ under which intervening on $A_t$ flips the outcome; the modified definition fixes witness variables at their realized values, but no choice of $\mathbf{W}$ can be evaluated here without executable mechanisms. \verdict{} reports the following descriptive peak-to-median check:
\begin{equation}
    \mathrm{cf}(t^*) >
    \mathrm{cf}_{(\lfloor T/2\rfloor)}+\epsilon,
    \qquad \epsilon=0.05.
    \label{eq:ac2}
\end{equation}
Here $\mathrm{cf}_{(j)}$ denotes the ascending, zero-indexed sorted score, so the threshold uses the upper median. This flag is not an AC2 test or a comparison with the runner-up. The top-two score margin is separate descriptive metadata; neither diagnostic establishes correctness. With human reasons, the peak-to-median flag fires on $176/184$ Who\&When traces.

\textbf{Parsimony convention (AC3-inspired).} Candidate causes are restricted to singleton action assignments, so this convention removes no nonempty proper subsets and does not establish actual causality. Among steps within $10^{-6}$ of the maximum score, \verdict{} reports the earliest,
\begin{equation}
    t^* = \min\bigl\{ t:\mathrm{cf}(t)>\max_{t'}\mathrm{cf}(t')-10^{-6} \bigr\},
    \label{eq:ac3}
\end{equation}
a deterministic reporting convention (earlier errors can enable later propagated ones), not a uniqueness claim.

\paragraph{Template-resampling intervals} Conditional on the selected $t^*$, the bootstrap summarizes sensitivity to reweighting its fixed candidate bank. \verdict{} converts each $\tilde a_t^{(k)}$ into a per-candidate impact $I_{t,k} = \cos(\mathrm{emb}(\tilde{a}_t^{(k)}), \mathrm{emb}(g))$ (so $I_t$ in Eq.~\eqref{eq:impact} equals $\tfrac{1}{K_{\text{cf}}}\sum_k I_{t,k}$) and a binary reference-alignment indicator $o_{t,k}=\mathbf{1}[I_{t,k}\geq \delta]$ with $\delta{=}0.35$; $o_{t,k}$ is a deterministic proxy (not the true outcome). For step $t^*$, draw $N_{\mathrm{boot}}$ resamples of size $K_{\text{cf}}$ with replacement from $(o_{t^*,k})_{k=1}^{K_{\text{cf}}}$, with means $\hat\theta_b=\tfrac{1}{K_{\text{cf}}}\sum_k o^{(b)}_{t^*,k}$ for $b=1,\ldots,N_{\mathrm{boot}}$; with $\theta^{(q)}$ the empirical $q$-quantile of $\{\hat\theta_b\}_{b=1}^{N_{\mathrm{boot}}}$,
\begin{equation}
    \mathrm{CI}_{95\%}
    =
    \bigl[
    \theta^{(0.025)},\theta^{(0.975)}
    \bigr].
    \label{eq:ci95}
\end{equation}
The selected step is held fixed throughout resampling, with a fresh seed $42$ per attribution. The interval measures candidate-bank reweighting sensitivity, not stability of step selection or a calibrated probability of correctness. Threshold $\delta$ affects only this interval, and $\epsilon$ only the contrast flag.

\paragraph{Trace summary} Finally, a fixed template presents the selected action, preceding context, subsequent steps, and final failure~\citep{miller2019explanation}. This summary follows trace order and is reproducible; it does not verify causal propagation.

\paragraph{Worked diagnosis}
Table~\ref{tab:worked_diagnosis} illustrates a correct diagnosis on seven-step Algorithm-Generated trace $5$. WebServing and GamingAwards experts act at steps $0$ and $1$; the DataVerification expert acts at $2$--$6$. The verifier counts revisions before the release date instead of the start of the release month. Step $2$ has raw values $R_2=0.3168$, $D_2=0.7213$, $I_2=0.3461$, and $B_2=0.1758$. Its normalized signals yield a weighted sum of $0.70$ and prior $-0.03$, giving $\mathrm{cf}(2)=0.67$. This step and agent match the annotation. The runner-up is step $4$ ($0.62$); the upper median is $0.495$, so the flag holds ($0.67>0.545$). Two of step $2$'s ten template indicators are positive, yielding $[0,0.50]$ with $1{,}000$ resamples and seed $42$, conditional on this selected step.

\begin{table}[t]
\centering
\caption{Normalized signals, prior, and score for trace 5~\citep{zhang2025agent}. Step 2 includes ``Re-examine and validate the revision history collection mechanism via the Wikipedia API.''}
\label{tab:worked_diagnosis}
\fontsize{9}{10}\selectfont
\begin{tabular}{@{}crrrrrr@{}}
\toprule
$t$ & $\widetilde R$ & $\widetilde D$ & $\widetilde I$ & $\widetilde B$ & $\pi$ & $\mathrm{cf}$ \\
\midrule
$0$ & $1/6$ & $5/6$ & $1/2$ & $1$   & $0$     & $0.5500$ \\
$1$ & $0$   & $1/2$ & $1$   & $1/2$ & $0$     & $0.4500$ \\
$\mathbf{2}$ & $5/6$ & $1$ & $1/6$ & $5/6$ & $-0.03$ & $\mathbf{0.6700}$ \\
$3$ & $1/3$ & $2/3$ & $5/6$ & $1/3$ & $-0.03$ & $0.4950$ \\
$4$ & $1$   & $0$   & $2/3$ & $2/3$ & $-0.03$ & $0.6200$ \\
$5$ & $2/3$ & $1/3$ & $1/3$ & $1/6$ & $-0.03$ & $0.3867$ \\
$6$ & $1/2$ & $1/6$ & $0$   & $0$   & $-0.03$ & $0.1783$ \\
\bottomrule
\end{tabular}
\end{table}

\setcounter{topnumber}{1}
\section{Experimental Results}
\label{sec:experiments}

\paragraph{Benchmark} We evaluate \verdict{} on the \textbf{Who\&When}~\citep{zhang2025agent} benchmark, which has two subsets: \emph{Algorithm-Generated} traces from CaptainAgent~\citep{song2024captainagent}, short and dynamic ($n{=}126$, mean $6.3$ retained steps); and \emph{Hand-Crafted} traces from Magentic-One~\citep{fourney2024magentic}, long hub-and-spoke traces with five fixed agents ($n{=}58$, mean $50.1$ steps, range $3$--$128$). Each trace has expert-annotated ground truth (responsible agent, decisive step, natural-language failure reason).

\paragraph{Baselines, metrics, and inputs} We compare \verdict{} with the three original Who\&When prompting regimes (All-at-Once, Step-by-Step, and Binary Search)~\citep{zhang2025agent}, A2P~\citep{west2025a2p}, FAMAS~\citep{ge2025famas}, and RAFFLES~\citep{zhu2026raffles}, alongside local semantic controls and Qwen2.5-7B judges. Agent accuracy compares actor identities; exact-step and Step$\pm1$ compare retained-message indices independently of agent accuracy. All local methods share the same loader and mapped labels; failed predictions count as wrong out of all $184$ traces. Seven label-mapping cases involve inconsistent annotations or duplicate messages; alternative handling gives $52$--$54$ exact-step hits for the canonical configuration. Published results use their original scoring protocols and are descriptive comparisons.

The main \verdict{} configuration consumes the task $q$, trace, expected answer $y^\star$, and annotated failure reason $r_{\mathrm{fail}}$. Human-reason results are annotation-assisted: the reason names the annotated agent in $78/184$ traces. The automatic-reason variant reads $q$, the trace, $y^\star$, and the system type, with no attribution labels. The local full-trace and shortlist judges receive identical reference information within each comparison. The published Who\&When rows average with- and without-answer settings; RAFFLES uses neither an expected answer nor a human reason. A2P's paper does not specify expected-answer access. FAMAS uses $20$ re-executions per trace and replay-success labels, whose computation is unspecified. Neither paper describes a human-reason input. SDBL reports $54$ Hand-Crafted traces, so we omit its aggregate from the $58$-trace comparison.

\paragraph{Implementation} \verdict{} uses \texttt{all-MiniLM-L6-v2}~\citep{reimers2019sentence} embeddings with $K_{\text{cf}}=10$, $\delta=0.35$, $\epsilon=0.05$, seed $42$, the weight schedule of Table~\ref{tab:adaptive_weights}, and the prior of Eq.~\eqref{eq:composite}. These settings were developed on Who\&When without a separate development split and frozen for the reported comparisons. Template-resampling intervals use $1{,}000$ resamples; aggregate confidence intervals and paired bootstrap differences use $10{,}000$. Scoring uses a local pretrained encoder with \emph{zero generative LLM calls}. A rerun of the archived configuration reproduced the rounded per-trace prediction file byte-for-byte. Recorded processing time was $39.5$\,s ($0.21$\,s/trace), including encoder loading; device and thread count were not recorded. The subsequent judge uses Qwen2.5-7B-Instruct with greedy decoding and one call per trace on an RTX~4090.

\begin{table}[t]
\centering
\caption{Weight schedule for Eq.~\eqref{eq:composite}. Without a reason, $\tilde R_t=\tilde B_t=0.5$; the boundary term contributes the same $0.05$ to every step before clipping.}
\label{tab:adaptive_weights}
\fontsize{9}{10}\selectfont
\begin{tabular}{llcccc}
\toprule
\textbf{Reason} & \textbf{Trace length $T$} & $w_R$ & $w_D$ & $w_I$ & $w_B$ \\
\midrule
no & any & 0.00 & 0.45 & 0.45 & 0.10 \\
yes & $T\le15$ & 0.35 & 0.20 & 0.25 & 0.20 \\
yes & $15<T\le40$ & 0.40 & 0.10 & 0.20 & 0.30 \\
yes & $T>40$ & 0.45 & 0.10 & 0.15 & 0.30 \\
\bottomrule
\end{tabular}
\end{table}

\subsection{Results on Who\&When}
\label{sec:results}
\textbf{Main Results.} Table~\ref{tab:main_results} shows that \verdict{} achieves $64.1\%$ agent, $29.3\%$ exact-step, and $52.7\%$ Step$\pm1$ accuracy ($118$, $54$, and $97$ of $184$). Aggregate bootstrap $95\%$ intervals are $[57.1,70.7]$, $[22.8,35.9]$, and $[45.7,60.3]$, respectively; Hand-Crafted exact-step accuracy is $9/58$, with interval $[6.9,25.9]\%$. These intervals reflect \verdict{}'s sampling variability; paired predictions are unavailable for the published baselines. Its agent and exact-step point estimates exceed the three original Who\&When prompting regimes. Restricting those regimes to access to the expected answer gives best aggregate values of $54.6\%$ agent and $19.7\%$ step accuracy; \verdict{}'s human-reason configuration additionally uses $r_{\mathrm{fail}}$.

\begin{table}[t]
\centering
\caption{Who\&When accuracy (\%). Pairs give agent/exact-step accuracy. Overall scores use subset sizes ($126$, $58$) and unrounded values where available. Dashes mark unreported overall Step$\pm1$ scores. The first three rows~\citep{zhang2025agent} average GPT-4o with and without answers. A2P uses gpt-oss-120b (published) or Qwen2.5-7B (local). RAFFLES uses Sonnet~4 ($K=2$). Inputs differ. Bold marks maxima and zero LLM calls.}
\label{tab:main_results}
\fontsize{9}{10}\selectfont
\setlength{\tabcolsep}{3.5pt}
\begin{tabular}{@{}lccccc@{}}
\toprule
\textbf{Method} & \textbf{Alg.} & \textbf{Hand} & \textbf{Overall} & $\pm1$ & \textbf{Calls} \\
\midrule
\multicolumn{6}{l}{\emph{Published methods}} \\
All-at-Once & 52.7/13.0 & 54.3/4.4 & 53.2/10.3 & --- & 1 \\
Step-by-Step & 30.6/20.4 & 33.6/7.9 & 31.6/16.5 & --- & many \\
Binary Search & 37.1/20.3 & 44.0/6.9 & 39.3/16.1 & --- & many \\
A2P~\citep{west2025a2p} & 65.4/47.5 & 58.6/29.3 & 63.3/41.7 & --- & 1 \\
FAMAS~\citep{ge2025famas} & 55.6/23.8 & 62.1/\textbf{41.4} & 57.6/29.3 & --- & many \\
RAFFLES~\citep{zhu2026raffles} & \textbf{67.5}/\textbf{51.6} & 60.3/22.4 & \textbf{65.2}/\textbf{42.4} & --- & many \\
\midrule
\multicolumn{6}{l}{\emph{Local (failures scored wrong)}} \\
A2P~\citep{west2025a2p} & 50.8/32.5 & 36.2/12.1 & 46.2/26.1 & 41.8 & 1 \\
\verdict{} (human) & 60.3/35.7 & \textbf{72.4}/15.5 & 64.1/29.3 & \textbf{52.7} & \textbf{0} \\
\verdict{} (auto) & 53.2/31.0 & 63.8/13.8 & 56.5/25.5 & 48.4 & \textbf{0} \\
\bottomrule
\end{tabular}
\end{table}

A2P and RAFFLES report higher exact-step accuracy using large LLMs. \verdict{} supplies a complete candidate ranking without generative LLM calls. Table~\ref{tab:controls} isolates the local comparison under shared preprocessing. Reason cosine ranks steps by $R_t$ in Eq.~\eqref{eq:reason}, without candidate construction, role priors, or an AE-SCM; the predicted agent is the selected step's recorded actor. Both Who\&When subsets use the same preprocessing and label mapping. The expected answer is not used in this baseline's score. Reason cosine gives $50.8/24.6\%$ agent/step accuracy on Algorithm-Generated and $48.3/13.8\%$ on Hand-Crafted. Relative to reason-cosine ranking, the observed overall gains are $14.1$ percentage points for agent and $8.2$ for exact-step accuracy. These differences do not reach significance after Holm correction over the $96$ baseline comparisons (adjusted $p=0.059$ and $1.0$). The per-subset majority-agent oracle, fitted on evaluation labels, gives $14.3/56.9\%$ agent accuracy (Algorithm-Generated/Hand-Crafted); leave-one-trace-out label frequencies restricted to agents present give $38.1/58.6\%$. On Hand-Crafted traces, the role prior alone reaches $75.9/19.0\%$ agent/step accuracy versus $72.4/15.5\%$ for \verdict{}; neither paired difference is significant.

\begin{table}[t]
\centering
\caption{Local controls and input ablations on all $184$ traces. All rows read $q$ and the trace; annotation access is grouped below. Role-only scoring also reads the human reason. Bold marks the best value within each input group.}
\label{tab:controls}
\fontsize{9}{10}\selectfont
\setlength{\tabcolsep}{3.5pt}
\begin{tabular}{@{}lrrr@{}}
\toprule
\textbf{Method} & \textbf{Agent} & \textbf{Step} & \textbf{Step$\pm1$} \\
\midrule
\multicolumn{4}{l}{\emph{With expected answer and human reason}} \\
Reason cosine & 50.0\% & 21.2\% & 49.5\% \\
Answer dissimilarity & 49.5\% & 10.9\% & 34.2\% \\
Reason/answer rank average & 49.5\% & 18.5\% & 46.7\% \\
Role prior only & 57.6\% & 17.4\% & 39.1\% \\
\verdict{} & \textbf{64.1\%} & \textbf{29.3\%} & \textbf{52.7\%} \\
\midrule
\multicolumn{4}{l}{\emph{With expected answer, no human reason}} \\
Full-trace Qwen2.5-7B & 54.3\% & 22.8\% & 44.6\% \\
A2P-Qwen2.5-7B & 46.2\% & \textbf{26.1\%} & 41.8\% \\
\verdict{} (automatic reason) & \textbf{56.5\%} & 25.5\% & 48.4\% \\
\verdict{} (reason absent) & 50.0\% & 24.5\% & \textbf{49.5\%} \\
\midrule
\multicolumn{4}{l}{\emph{Without either annotation}} \\
\verdict{} (task and trace) & 51.6\% & 16.8\% & 35.9\% \\
\verdict{} (observed output) & \textbf{57.6\%} & \textbf{21.2\%} & \textbf{38.6\%} \\
\bottomrule
\end{tabular}
\end{table}

\paragraph{Diagnostic inputs} Table~\ref{tab:controls} reports reason and answer removals from every pathway, verified by canary and non-interference checks. The automatic-reason and reason-absent rows retain the expected answer; the observed-output variant uses the observed output as a failure description, not a correct-answer target. With only the expected answer withheld and the human reason retained, accuracy is $62.5/31.0\%$; $6/184$ reasons contain the expected answer verbatim. Automatic-reason \verdict{} differs non-significantly from the input-matched full-trace Qwen judge ($54.3/22.8\%$; paired $p=0.70/0.60$). The judge's $13$ memory failures and one invalid attribution count as wrong.

The local A2P-Qwen judge uses the same inputs, with $20$ memory failures and one invalid attribution counted wrong. Reason discriminability (cosine similarity to the decisive step minus mean similarity to other steps) averages $0.0652$ for automatic and $0.0649$ for human reasons (paired $p=0.98$), without establishing equivalence.

\begin{figure}[t]
\centering
\includegraphics[width=\linewidth]{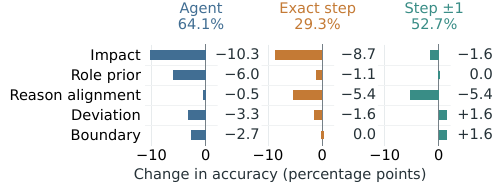}
\caption{Component removals on Who\&When: percentage-point changes from $64.1/29.3/52.7\%$ agent/exact-step/Step$\pm1$ accuracy. These descriptive ablations do not establish significant component gains.}
\Description{Three aligned horizontal-bar panels show agent, exact-step, and Step-plus-or-minus-one accuracy changes for five component removals. All fifteen differences and three baseline accuracies are labeled.}
\label{fig:ablation}
\end{figure}

\paragraph{Component contributions} Figure~\ref{fig:ablation} removes one component at a time; remaining semantic weights are renormalized, while removing the prior leaves those weights unchanged. Removing Impact produces the largest observed exact-step reduction, from $29.3\%$ to $20.7\%$. Removing the direct reason-alignment term is not a reason-absent run: reasons still enter the templates, reference text, boundary, and prior. Uniform weights give $65.8\%$ agent and $28.8\%$ exact-step accuracy, close to the fixed schedule's point estimates, with no significant paired difference. Shuffling only the agent-to-prior lookup, with templates unchanged, gives $59.8\pm1.6\%$ agent and $29.1\pm1.0\%$ step accuracy (mean$\pm$SD over $20$ seeds).

\paragraph{Held-out checks} In five-fold cross-validation, we fit one weight vector for all trace lengths on four folds. Mean held-out accuracy was $68.5\%$ for agents and $33.0\%$ for exact steps. This check covers weight fitting only. The templates and role rules were developed on Who\&When. We also tested $106$ variants that propagate scores along graph edges or downweight deeper steps. Selecting variants on the training folds across $54$ cross-validation settings gave $63.6\%$ agent and $29.9\%$ exact-step accuracy on average, with no consistent gain over the original ranker.

\paragraph{Parameter sensitivity} With other settings unchanged, agent accuracy is $62.5\%$ at $K_{\mathrm{cf}}=5$, $61.4\%$ with MiniLM-L12, and $67.4\%$ at prior scale $2.0$, versus $64.1\%$ by default. The prior-scale result is post-hoc. MiniLM-L6 gave the highest agent accuracy among six encoders. Two alternative boundary windows tie the default; cosine and Pearson agree on $183/184$ predictions and have identical accuracy. Candidate, window, similarity, and encoder sweeps comprise $22$ runs ($19$ distinct configurations); the seven-scale prior sweep is separate. Defaults remain unchanged.

Across the six raw-signal pairs, mean signed within-trace Spearman correlations obey $|\bar\rho|\leq0.35$ (human reasons, $T\ge3$): $R$--$B$ is $0.32$ and $D$--$I$ is $-0.23$. Their correlations with action-to-answer cosine similarity are $-0.27$ for $D$ and $0.05$ for $I$. These signed averages do not establish independent information sources. Negative template-interval width has AUROC $0.483$ for exact-step correctness, supporting its interpretation as template sensitivity rather than correctness confidence.

\subsection{VERDICT as a First-Stage Retriever}
\label{sec:retrieval}
Beyond single-step prediction, \verdict{}'s scores form a ranked list over candidate steps. The ground-truth decisive step appears in the top-$5$ for $77.2\%$ of all Who\&When traces ($142/184$; $92.1\%$ Algorithm-Generated, $44.8\%$ Hand-Crafted), and in the top-$10$ for $88.0\%$ overall ($162/184$; $100.0\%$ Algorithm-Generated, $62.1\%$ Hand-Crafted). Algorithm-Generated top-$10$ coverage is exhaustive because every trace has at most ten steps. Mean ground-truth rank is $2.65$ on Algorithm-Generated and $12.84$ on Hand-Crafted. 

Random ordering on Hand-Crafted gives expected top-$5$/top-$10$ coverage of $22.2/37.7\%$; both gains survive Holm correction over $54$ retrieval tests ($p<0.001$). Reason cosine reaches $36.2/53.4\%$, with no significant paired gain for \verdict{} (unadjusted $p=0.27/0.18$). A reason-free worker-first chronological ordering reaches $62.1\%$ top-$5$ versus \verdict{}'s $44.8\%$ (exploratory, unadjusted $p=0.053$). Thus superiority over simple semantic or role-based retrieval is not established; Hand-Crafted differs in architecture as well as length.

\paragraph{Shortlist followed by a judge} We compare Qwen2.5-7B-Instruct on the full trace and on the top five steps in chronological order with original indices. Both use the same prompt template, parser, task, expected answer, and human reason. The shortlist yields $131$ agent and $74$ exact-step hits out of $184$, versus $123$ and $65$ for the full trace. The differences in Table~\ref{tab:hybrid} are not significant (exploratory $p=0.18/0.16$). This does not establish equivalence.

\begin{table}[t]
\centering
\caption{Annotation-assisted Qwen2.5-7B comparison. Accuracy uses all $184$ traces, with failures scored wrong. Prompt tokens are means over the $171$ traces where both judges ran and exclude \verdict{}'s preprocessing cost.}
\label{tab:hybrid}
\fontsize{9}{10}\selectfont
\begin{tabular}{lrr}
\toprule
\textbf{Measure} & \textbf{Full trace} & \textbf{\verdict{} top-5} \\
\midrule
Agent accuracy & 66.8\% & \textbf{71.2\%} \\
Exact-step accuracy & 35.3\% & \textbf{40.2\%} \\
Step$\pm1$ accuracy & 52.7\% & \textbf{54.3\%} \\
Mean prompt tokens & 4,571 & \textbf{2,409} \\
GPU out-of-memory failures & 13 & \textbf{0} \\
\bottomrule
\end{tabular}
\end{table}

On the $171$ jointly completed traces, the shortlist identified $122$ agents and $71$ exact steps, versus $123$ and $65$ for the full trace. Mean prompt length fell by $47\%$ ($4{,}571$ to $2{,}409$ tokens). The shortlist adds one LLM call per trace to \verdict{} and avoids all $13$ full-trace memory failures on the same $24$\,GB GPU. In a separate run with extended context, all $184$ traces completed. The shortlist gave $131$ correct agents and $74$ exact steps, versus $132$ and $64$ for the full trace. Across two matched stopping rules, shortlisting reduced judge time by $30$--$41\%$ and end-to-end time, including retrieval, by $10$--$18\%$.

\paragraph{Transfer to TraceElephant} We applied \verdict{} without retuning to $220$ failed runs from three systems in TraceElephant~\citep{chen-etal-2026-seeing}. The annotated step appeared in the top five on $47.7\%$ of runs, compared with $29.4\%$ for random selection. Agent and exact-step accuracy were $58.2\%$ and $12.3\%$, respectively, compared with $52\%$ and $6\%$ for random guessing. These tests evaluate attribution and retrieval. We did not test whether repairing the selected action would lead to a successful run.

\section{Conclusion}
\label{sec:conclusion}
We introduced \verdict{}, a deterministic framework for multi-agent failure attribution. Its architecture-derived scaffold defines the counterfactual target, while semantic comparisons and recorded roles produce a ranked list of candidate steps with zero LLM calls. On Who\&When, the annotation-assisted configuration achieves $64.1\%$ agent and $29.3\%$ exact-step accuracy. A top-five shortlist followed by a Qwen2.5-7B judge reaches $71.2\%$ and $40.2\%$ in the annotation-assisted setting and reduces judge prompt tokens by $47\%$ on completed pairs with identical reference information. These results support \verdict{} as a low-cost first-stage retriever with inspectable diagnostic computations.

\FloatBarrier
\begin{acks}
Xia Wang's contribution to this work was supported in part by the
\grantsponsor{NSF}{National Science Foundation}{https://www.nsf.gov/}
(NSF) under Grant No.~\grantnum{NSF}{2434400}.
The opinions, findings, conclusions and recommendations expressed here
are those of the authors and do not necessarily reflect the views of the
National Science Foundation.
\end{acks}

\setlength{\bibsep}{3pt plus 1pt minus 1pt}
\interlinepenalty=10000
\AddToHookNext{shipout/after}{\balance}
\bibliographystyle{ACM-Reference-Format}
\bibliography{references}


\begin{thebibliography}{28}


\ifx \showCODEN    \undefined \def \showCODEN     #1{\unskip}     \fi
\ifx \showISBNx    \undefined \def \showISBNx     #1{\unskip}     \fi
\ifx \showISBNxiii \undefined \def \showISBNxiii  #1{\unskip}     \fi
\ifx \showISSN     \undefined \def \showISSN      #1{\unskip}     \fi
\ifx \showLCCN     \undefined \def \showLCCN      #1{\unskip}     \fi
\ifx \shownote     \undefined \def \shownote      #1{#1}          \fi
\ifx \showarticletitle \undefined \def \showarticletitle #1{#1}   \fi
\ifx \showURL      \undefined \def \showURL       {\relax}        \fi
\providecommand\bibfield[2]{#2}
\providecommand\bibinfo[2]{#2}
\providecommand\natexlab[1]{#1}
\providecommand\showeprint[2][]{arXiv:#2}

\bibitem[Abreu et~al\mbox{.}(2007)]%
        {abreu2007accuracy}
\bibfield{author}{\bibinfo{person}{Rui Abreu}, \bibinfo{person}{Peter
  Zoeteweij}, {and} \bibinfo{person}{Arjan J.~C. van Gemund}.}
  \bibinfo{year}{2007}\natexlab{}.
\newblock \showarticletitle{On the Accuracy of Spectrum-based Fault
  Localization}. In \bibinfo{booktitle}{\emph{Testing: Academic and Industrial
  Conference Practice and Research Techniques}}. \bibinfo{publisher}{IEEE},
  \bibinfo{address}{Piscataway, NJ, USA}, \bibinfo{pages}{89--98}.
\newblock


\bibitem[Ardissono et~al\mbox{.}(2005)]%
        {ardissono2005cooperative}
\bibfield{author}{\bibinfo{person}{Liliana Ardissono}, \bibinfo{person}{Luca
  Console}, \bibinfo{person}{Anna Goy}, \bibinfo{person}{Giovanna Petrone},
  \bibinfo{person}{Claudia Picardi}, \bibinfo{person}{Marino Segnan}, {and}
  \bibinfo{person}{Daniele Theseider~Dupr{\'e}}.}
  \bibinfo{year}{2005}\natexlab{}.
\newblock \showarticletitle{Cooperative Model-Based Diagnosis of Web Services}.
  In \bibinfo{booktitle}{\emph{16th International Workshop on Principles of
  Diagnosis (DX-05)}}. \bibinfo{publisher}{NASA, Intelligent Systems Division
  at Ames Research Center}, \bibinfo{address}{Moffett Field, CA, USA},
  \bibinfo{pages}{125--130}.
\newblock
\urldef\tempurl%
\url{https://hdl.handle.net/2318/19153}
\showURL{%
\tempurl}


\bibitem[Cemri et~al\mbox{.}(2025)]%
        {cemri2025multi}
\bibfield{author}{\bibinfo{person}{Mert Cemri}, \bibinfo{person}{Melissa~Z.
  Pan}, \bibinfo{person}{Shuyi Yang}, \bibinfo{person}{Lakshya~A. Agrawal},
  \bibinfo{person}{Bhavya Chopra}, \bibinfo{person}{Rishabh Tiwari},
  \bibinfo{person}{Kurt Keutzer}, \bibinfo{person}{Aditya Parameswaran},
  \bibinfo{person}{Dan Klein}, \bibinfo{person}{Kannan Ramchandran},
  \bibinfo{person}{Matei Zaharia}, \bibinfo{person}{Joseph~E. Gonzalez}, {and}
  \bibinfo{person}{Ion Stoica}.} \bibinfo{year}{2025}\natexlab{}.
\newblock \showarticletitle{Why Do Multi-Agent {LLM} Systems Fail?}. In
  \bibinfo{booktitle}{\emph{Advances in Neural Information Processing
  Systems}}, Vol.~\bibinfo{volume}{38}. \bibinfo{publisher}{Curran Associates,
  Inc.}, \bibinfo{address}{Red Hook, NY, USA}, \bibinfo{pages}{135676--135729}.
\newblock
\href{https://doi.org/10.52202/085713-4082}{doi:\nolinkurl{10.52202/085713-4082}}


\bibitem[Chandola et~al\mbox{.}(2009)]%
        {chandola2009anomaly}
\bibfield{author}{\bibinfo{person}{Varun Chandola}, \bibinfo{person}{Arindam
  Banerjee}, {and} \bibinfo{person}{Vipin Kumar}.}
  \bibinfo{year}{2009}\natexlab{}.
\newblock \showarticletitle{Anomaly Detection: A Survey}.
\newblock \bibinfo{journal}{\emph{Comput. Surveys}} \bibinfo{volume}{41},
  \bibinfo{number}{3}, Article \bibinfo{articleno}{15} (\bibinfo{year}{2009}),
  \bibinfo{numpages}{58}~pages.
\newblock
\href{https://doi.org/10.1145/1541880.1541882}{doi:\nolinkurl{10.1145/1541880.1541882}}


\bibitem[Chen et~al\mbox{.}(2026)]%
        {chen-etal-2026-seeing}
\bibfield{author}{\bibinfo{person}{Mengzhuo Chen}, \bibinfo{person}{Junjie
  Wang}, \bibinfo{person}{Fangwen Mu}, \bibinfo{person}{Yawen Wang},
  \bibinfo{person}{Zhe Liu}, \bibinfo{person}{Huanxiang Feng}, {and}
  \bibinfo{person}{Qing Wang}.} \bibinfo{year}{2026}\natexlab{}.
\newblock \showarticletitle{Seeing the Whole Elephant: A Benchmark for Failure
  Attribution in {LLM}-based Multi-Agent Systems}. In
  \bibinfo{booktitle}{\emph{Proceedings of the 64th Annual Meeting of the
  {A}ssociation for {C}omputational {L}inguistics (Volume 1: Long Papers)}}.
  \bibinfo{publisher}{Association for Computational Linguistics},
  \bibinfo{address}{San Diego, California, United States},
  \bibinfo{pages}{19888--19905}.
\newblock
\showISBNx{979-8-89176-390-6}
\href{https://doi.org/10.18653/v1/2026.acl-long.912}{doi:\nolinkurl{10.18653/v1/2026.acl-long.912}}


\bibitem[Fenton-Glynn(2017)]%
        {fentonglynn2017}
\bibfield{author}{\bibinfo{person}{Luke Fenton-Glynn}.}
  \bibinfo{year}{2017}\natexlab{}.
\newblock \showarticletitle{A Proposed Probabilistic Extension of the {H}alpern
  and {P}earl Definition of `Actual Cause'}.
\newblock \bibinfo{journal}{\emph{The British Journal for the Philosophy of
  Science}} \bibinfo{volume}{68}, \bibinfo{number}{4} (\bibinfo{year}{2017}),
  \bibinfo{pages}{1061--1124}.
\newblock
\href{https://doi.org/10.1093/bjps/axv056}{doi:\nolinkurl{10.1093/bjps/axv056}}


\bibitem[Fourney et~al\mbox{.}(2024)]%
        {fourney2024magentic}
\bibfield{author}{\bibinfo{person}{Adam Fourney}, \bibinfo{person}{Gagan
  Bansal}, \bibinfo{person}{Hussein Mozannar}, \bibinfo{person}{Cheng Tan},
  \bibinfo{person}{Eduardo Salinas}, \bibinfo{person}{Erkang Zhu},
  \bibinfo{person}{Friederike Niedtner}, \bibinfo{person}{Grace Proebsting},
  \bibinfo{person}{Griffin Bassman}, \bibinfo{person}{Jack Gerrits},
  \bibinfo{person}{Jacob Alber}, \bibinfo{person}{Peter Chang},
  \bibinfo{person}{Ricky Loynd}, \bibinfo{person}{Robert West},
  \bibinfo{person}{Victor Dibia}, \bibinfo{person}{Ahmed Awadallah},
  \bibinfo{person}{Ece Kamar}, \bibinfo{person}{Rafah Hosn}, {and}
  \bibinfo{person}{Saleema Amershi}.} \bibinfo{year}{2024}\natexlab{}.
\newblock \bibinfo{title}{{Magentic-One}: A Generalist Multi-Agent System for
  Solving Complex Tasks}.
\newblock
\showeprint[arxiv]{2411.04468}~[cs.AI]


\bibitem[Ge et~al\mbox{.}(2025)]%
        {ge2025famas}
\bibfield{author}{\bibinfo{person}{Yu Ge}, \bibinfo{person}{Linna Xie},
  \bibinfo{person}{Zhong Li}, \bibinfo{person}{Yu Pei}, {and}
  \bibinfo{person}{Tian Zhang}.} \bibinfo{year}{2025}\natexlab{}.
\newblock \bibinfo{title}{Who is Introducing the Failure? Automatically
  Attributing Failures of Multi-Agent Systems via Spectrum Analysis}.
\newblock
\showeprint[arxiv]{2509.13782}~[cs.SE]


\bibitem[Halpern(2015)]%
        {halpern2015modification}
\bibfield{author}{\bibinfo{person}{Joseph~Y. Halpern}.}
  \bibinfo{year}{2015}\natexlab{}.
\newblock \showarticletitle{A Modification of the {Halpern-Pearl} Definition of
  Causality}. In \bibinfo{booktitle}{\emph{Proceedings of the 24th
  International Joint Conference on Artificial Intelligence (IJCAI)}}.
  \bibinfo{publisher}{AAAI Press / International Joint Conferences on
  Artificial Intelligence}, \bibinfo{address}{Palo Alto, CA, USA},
  \bibinfo{pages}{3022--3033}.
\newblock


\bibitem[Hong et~al\mbox{.}(2024)]%
        {hong2023metagpt}
\bibfield{author}{\bibinfo{person}{Sirui Hong}, \bibinfo{person}{Mingchen
  Zhuge}, \bibinfo{person}{Jonathan Chen}, \bibinfo{person}{Xiawu Zheng},
  \bibinfo{person}{Yuheng Cheng}, \bibinfo{person}{Jinlin Wang},
  \bibinfo{person}{Ceyao Zhang}, \bibinfo{person}{Zili Wang},
  \bibinfo{person}{Steven Ka~Shing Yau}, \bibinfo{person}{Zijuan Lin},
  \bibinfo{person}{Liyang Zhou}, \bibinfo{person}{Chenyu Ran},
  \bibinfo{person}{Lingfeng Xiao}, \bibinfo{person}{Chenglin Wu}, {and}
  \bibinfo{person}{J{\"u}rgen Schmidhuber}.} \bibinfo{year}{2024}\natexlab{}.
\newblock \bibinfo{title}{{MetaGPT}: Meta Programming for A Multi-Agent
  Collaborative Framework}.
\newblock \bibinfo{howpublished}{The Twelfth International Conference on
  Learning Representations}.
\newblock
\urldef\tempurl%
\url{https://openreview.net/forum?id=VtmBAGCN7o}
\showURL{%
\tempurl}


\bibitem[Jones and Harrold(2005)]%
        {jones2005empirical}
\bibfield{author}{\bibinfo{person}{James~A. Jones} {and}
  \bibinfo{person}{Mary~Jean Harrold}.} \bibinfo{year}{2005}\natexlab{}.
\newblock \showarticletitle{Empirical Evaluation of the {Tarantula} Automatic
  Fault-Localization Technique}. In \bibinfo{booktitle}{\emph{Proceedings of
  the 20th IEEE/ACM International Conference on Automated Software
  Engineering}}. \bibinfo{publisher}{Association for Computing Machinery},
  \bibinfo{address}{New York, NY, USA}, \bibinfo{pages}{273--282}.
\newblock
\href{https://doi.org/10.1145/1101908.1101949}{doi:\nolinkurl{10.1145/1101908.1101949}}


\bibitem[Li et~al\mbox{.}(2023)]%
        {li2023camel}
\bibfield{author}{\bibinfo{person}{Guohao Li}, \bibinfo{person}{Hasan Hammoud},
  \bibinfo{person}{Hani Itani}, \bibinfo{person}{Dmitrii Khizbullin}, {and}
  \bibinfo{person}{Bernard Ghanem}.} \bibinfo{year}{2023}\natexlab{}.
\newblock \showarticletitle{{CAMEL}: Communicative Agents for ``Mind''
  Exploration of Large Language Model Society}. In
  \bibinfo{booktitle}{\emph{Advances in Neural Information Processing
  Systems}}, Vol.~\bibinfo{volume}{36}. \bibinfo{publisher}{Curran Associates,
  Inc.}, \bibinfo{address}{Red Hook, NY, USA}, \bibinfo{pages}{51991--52008}.
\newblock
\href{https://doi.org/10.52202/075280-2264}{doi:\nolinkurl{10.52202/075280-2264}}


\bibitem[Li et~al\mbox{.}(2022)]%
        {li2022circa}
\bibfield{author}{\bibinfo{person}{Mingjie Li}, \bibinfo{person}{Zeyan Li},
  \bibinfo{person}{Kanglin Yin}, \bibinfo{person}{Xiaohui Nie},
  \bibinfo{person}{Wenchi Zhang}, \bibinfo{person}{Kaixin Sui}, {and}
  \bibinfo{person}{Dan Pei}.} \bibinfo{year}{2022}\natexlab{}.
\newblock \showarticletitle{{Causal Inference-Based Root Cause Analysis for
  Online Service Systems with Intervention Recognition}}. In
  \bibinfo{booktitle}{\emph{Proceedings of the 28th ACM SIGKDD Conference on
  Knowledge Discovery and Data Mining}}. \bibinfo{publisher}{Association for
  Computing Machinery}, \bibinfo{address}{New York, NY, USA},
  \bibinfo{pages}{3230--3240}.
\newblock
\href{https://doi.org/10.1145/3534678.3539041}{doi:\nolinkurl{10.1145/3534678.3539041}}


\bibitem[Lightman et~al\mbox{.}(2024)]%
        {lightman2023verify}
\bibfield{author}{\bibinfo{person}{Hunter Lightman}, \bibinfo{person}{Vineet
  Kosaraju}, \bibinfo{person}{Yuri Burda}, \bibinfo{person}{Harrison Edwards},
  \bibinfo{person}{Bowen Baker}, \bibinfo{person}{Teddy Lee},
  \bibinfo{person}{Jan Leike}, \bibinfo{person}{John Schulman},
  \bibinfo{person}{Ilya Sutskever}, {and} \bibinfo{person}{Karl Cobbe}.}
  \bibinfo{year}{2024}\natexlab{}.
\newblock \bibinfo{title}{Let's Verify Step by Step}.
\newblock \bibinfo{howpublished}{The Twelfth International Conference on
  Learning Representations}.
\newblock
\urldef\tempurl%
\url{https://arxiv.org/abs/2305.20050}
\showURL{%
\tempurl}


\bibitem[Mialon et~al\mbox{.}(2024)]%
        {mialon2023gaia}
\bibfield{author}{\bibinfo{person}{Gr{\'e}goire Mialon},
  \bibinfo{person}{Cl{\'e}mentine Fourrier}, \bibinfo{person}{Craig Swift},
  \bibinfo{person}{Thomas Wolf}, \bibinfo{person}{Yann LeCun}, {and}
  \bibinfo{person}{Thomas Scialom}.} \bibinfo{year}{2024}\natexlab{}.
\newblock \bibinfo{title}{{GAIA}: A Benchmark for General {AI} Assistants}.
\newblock \bibinfo{howpublished}{The Twelfth International Conference on
  Learning Representations}.
\newblock
\urldef\tempurl%
\url{https://openreview.net/forum?id=fibxvahvs3}
\showURL{%
\tempurl}


\bibitem[Miller(2019)]%
        {miller2019explanation}
\bibfield{author}{\bibinfo{person}{Tim Miller}.}
  \bibinfo{year}{2019}\natexlab{}.
\newblock \showarticletitle{Explanation in Artificial Intelligence: Insights
  from the Social Sciences}.
\newblock \bibinfo{journal}{\emph{Artificial Intelligence}}
  \bibinfo{volume}{267} (\bibinfo{year}{2019}), \bibinfo{pages}{1--38}.
\newblock
\href{https://doi.org/10.1016/j.artint.2018.07.007}{doi:\nolinkurl{10.1016/j.artint.2018.07.007}}


\bibitem[Pearl(2009)]%
        {pearl2009causality}
\bibfield{author}{\bibinfo{person}{Judea Pearl}.}
  \bibinfo{year}{2009}\natexlab{}.
\newblock \bibinfo{booktitle}{\emph{Causality: Models, Reasoning, and
  Inference} (\bibinfo{edition}{2} ed.)}.
\newblock \bibinfo{publisher}{Cambridge University Press},
  \bibinfo{address}{Cambridge, UK}.
\newblock
\href{https://doi.org/10.1017/CBO9780511803161}{doi:\nolinkurl{10.1017/CBO9780511803161}}


\bibitem[Reimers and Gurevych(2019)]%
        {reimers2019sentence}
\bibfield{author}{\bibinfo{person}{Nils Reimers} {and} \bibinfo{person}{Iryna
  Gurevych}.} \bibinfo{year}{2019}\natexlab{}.
\newblock \showarticletitle{Sentence-{BERT}: Sentence Embeddings using
  {S}iamese {BERT}-Networks}. In \bibinfo{booktitle}{\emph{Proceedings of the
  2019 Conference on Empirical Methods in Natural Language Processing and the
  9th International Joint Conference on Natural Language Processing
  (EMNLP-IJCNLP)}}. \bibinfo{publisher}{Association for Computational
  Linguistics}, \bibinfo{address}{Hong Kong, China},
  \bibinfo{pages}{3982--3992}.
\newblock
\href{https://doi.org/10.18653/v1/D19-1410}{doi:\nolinkurl{10.18653/v1/D19-1410}}


\bibitem[Song et~al\mbox{.}(2024)]%
        {song2024captainagent}
\bibfield{author}{\bibinfo{person}{Linxin Song}, \bibinfo{person}{Jiale Liu},
  \bibinfo{person}{Jieyu Zhang}, \bibinfo{person}{Shaokun Zhang},
  \bibinfo{person}{Ao Luo}, \bibinfo{person}{Shijian Wang},
  \bibinfo{person}{Qingyun Wu}, {and} \bibinfo{person}{Chi Wang}.}
  \bibinfo{year}{2024}\natexlab{}.
\newblock \bibinfo{title}{Adaptive In-Conversation Team Building for Language
  Model Agents}.
\newblock
\showeprint[arxiv]{2405.19425}~[cs.CL]


\bibitem[Sun et~al\mbox{.}(2026)]%
        {sun2026sdbl}
\bibfield{author}{\bibinfo{person}{Kai Sun}, \bibinfo{person}{Wenqiang Li},
  \bibinfo{person}{Bo Dong}, \bibinfo{person}{Yuxin Lin},
  \bibinfo{person}{Jingyao Zhang}, {and} \bibinfo{person}{Bin Shi}.}
  \bibinfo{year}{2026}\natexlab{}.
\newblock \showarticletitle{Scope Delineation before Localization: A Two-Stage
  Framework for Enhancing Failure Attribution in Multi-Agent Systems}.
\newblock \bibinfo{journal}{\emph{Proceedings of the AAAI Conference on
  Artificial Intelligence}} \bibinfo{volume}{40}, \bibinfo{number}{39}
  (\bibinfo{year}{2026}), \bibinfo{pages}{33108--33116}.
\newblock
\href{https://doi.org/10.1609/aaai.v40i39.40594}{doi:\nolinkurl{10.1609/aaai.v40i39.40594}}


\bibitem[West et~al\mbox{.}(2025)]%
        {west2025a2p}
\bibfield{author}{\bibinfo{person}{Alva West}, \bibinfo{person}{Yixuan Weng},
  \bibinfo{person}{Minjun Zhu}, \bibinfo{person}{Zhen Lin},
  \bibinfo{person}{Zhiyuan Ning}, {and} \bibinfo{person}{Yue Zhang}.}
  \bibinfo{year}{2025}\natexlab{}.
\newblock \bibinfo{title}{{Abduct, Act, Predict}: Scaffolding Causal Inference
  for Automated Failure Attribution in Multi-Agent Systems}.
\newblock
\showeprint[arxiv]{2509.10401}~[cs.AI]


\bibitem[Wong et~al\mbox{.}(2016)]%
        {wong2016survey}
\bibfield{author}{\bibinfo{person}{W.~Eric Wong}, \bibinfo{person}{Ruizhi Gao},
  \bibinfo{person}{Yihao Li}, \bibinfo{person}{Rui Abreu}, {and}
  \bibinfo{person}{Franz Wotawa}.} \bibinfo{year}{2016}\natexlab{}.
\newblock \showarticletitle{A Survey on Software Fault Localization}.
\newblock \bibinfo{journal}{\emph{IEEE Transactions on Software Engineering}}
  \bibinfo{volume}{42}, \bibinfo{number}{8} (\bibinfo{year}{2016}),
  \bibinfo{pages}{707--740}.
\newblock
\href{https://doi.org/10.1109/TSE.2016.2521368}{doi:\nolinkurl{10.1109/TSE.2016.2521368}}


\bibitem[Yao et~al\mbox{.}(2023)]%
        {yao2022react}
\bibfield{author}{\bibinfo{person}{Shunyu Yao}, \bibinfo{person}{Jeffrey Zhao},
  \bibinfo{person}{Dian Yu}, \bibinfo{person}{Nan Du}, \bibinfo{person}{Izhak
  Shafran}, \bibinfo{person}{Karthik Narasimhan}, {and} \bibinfo{person}{Yuan
  Cao}.} \bibinfo{year}{2023}\natexlab{}.
\newblock \bibinfo{title}{{ReAct}: Synergizing Reasoning and Acting in Language
  Models}.
\newblock \bibinfo{howpublished}{The Eleventh International Conference on
  Learning Representations}.
\newblock
\urldef\tempurl%
\url{https://openreview.net/forum?id=WE_vluYUL-X}
\showURL{%
\tempurl}


\bibitem[Yu et~al\mbox{.}(2026)]%
        {yu2025correct}
\bibfield{author}{\bibinfo{person}{Yifan Yu}, \bibinfo{person}{Moyan Li},
  \bibinfo{person}{Shaoyuan Xu}, \bibinfo{person}{Jinmiao Fu},
  \bibinfo{person}{Xinhai Hou}, \bibinfo{person}{Fan Lai}, {and}
  \bibinfo{person}{Bryan Wang}.} \bibinfo{year}{2026}\natexlab{}.
\newblock \showarticletitle{{CORRECT}: {CO}ndensed e{R}ror {REC}ognition via
  knowledge {T}ransfer in multi-agent systems}. In
  \bibinfo{booktitle}{\emph{Proceedings of the 43rd International Conference on
  Machine Learning}} \emph{(\bibinfo{series}{Proceedings of Machine Learning
  Research}, Vol.~\bibinfo{volume}{306})}. \bibinfo{publisher}{PMLR},
  \bibinfo{address}{Seoul, South Korea}, \bibinfo{pages}{150564--150581}.
\newblock
\urldef\tempurl%
\url{https://proceedings.mlr.press/v306/yu26x.html}
\showURL{%
\tempurl}


\bibitem[Zhang et~al\mbox{.}(2025)]%
        {zhang2025agent}
\bibfield{author}{\bibinfo{person}{Shaokun Zhang}, \bibinfo{person}{Ming Yin},
  \bibinfo{person}{Jieyu Zhang}, \bibinfo{person}{Jiale Liu},
  \bibinfo{person}{Zhiguang Han}, \bibinfo{person}{Jingyang Zhang},
  \bibinfo{person}{Beibin Li}, \bibinfo{person}{Chi Wang},
  \bibinfo{person}{Huazheng Wang}, \bibinfo{person}{Yiran Chen}, {and}
  \bibinfo{person}{Qingyun Wu}.} \bibinfo{year}{2025}\natexlab{}.
\newblock \showarticletitle{Which Agent Causes Task Failures and When? On
  Automated Failure Attribution of {LLM} Multi-Agent Systems}. In
  \bibinfo{booktitle}{\emph{Proceedings of the 42nd International Conference on
  Machine Learning}} \emph{(\bibinfo{series}{Proceedings of Machine Learning
  Research}, Vol.~\bibinfo{volume}{267})}. \bibinfo{publisher}{PMLR},
  \bibinfo{address}{Vancouver, Canada}, \bibinfo{pages}{76583--76599}.
\newblock
\urldef\tempurl%
\url{https://proceedings.mlr.press/v267/zhang25cq.html}
\showURL{%
\tempurl}


\bibitem[Zheng et~al\mbox{.}(2023)]%
        {zheng2023judging}
\bibfield{author}{\bibinfo{person}{Lianmin Zheng}, \bibinfo{person}{Wei-Lin
  Chiang}, \bibinfo{person}{Ying Sheng}, \bibinfo{person}{Siyuan Zhuang},
  \bibinfo{person}{Zhanghao Wu}, \bibinfo{person}{Yonghao Zhuang},
  \bibinfo{person}{Zi Lin}, \bibinfo{person}{Zhuohan Li},
  \bibinfo{person}{Dacheng Li}, \bibinfo{person}{Eric~P. Xing},
  \bibinfo{person}{Hao Zhang}, \bibinfo{person}{Joseph~E. Gonzalez}, {and}
  \bibinfo{person}{Ion Stoica}.} \bibinfo{year}{2023}\natexlab{}.
\newblock \showarticletitle{Judging {LLM}-as-a-Judge with {MT}-Bench and
  Chatbot Arena}. In \bibinfo{booktitle}{\emph{Advances in Neural Information
  Processing Systems}}, Vol.~\bibinfo{volume}{36}. \bibinfo{publisher}{Curran
  Associates, Inc.}, \bibinfo{address}{Red Hook, NY, USA},
  \bibinfo{pages}{46595--46623}.
\newblock
\href{https://doi.org/10.52202/075280-2020}{doi:\nolinkurl{10.52202/075280-2020}}


\bibitem[Zhou et~al\mbox{.}(2024)]%
        {zhou2023webarena}
\bibfield{author}{\bibinfo{person}{Shuyan Zhou}, \bibinfo{person}{Frank~F. Xu},
  \bibinfo{person}{Hao Zhu}, \bibinfo{person}{Xuhui Zhou},
  \bibinfo{person}{Robert Lo}, \bibinfo{person}{Abishek Sridhar},
  \bibinfo{person}{Xianyi Cheng}, \bibinfo{person}{Tianyue Ou},
  \bibinfo{person}{Yonatan Bisk}, \bibinfo{person}{Daniel Fried},
  \bibinfo{person}{Uri Alon}, {and} \bibinfo{person}{Graham Neubig}.}
  \bibinfo{year}{2024}\natexlab{}.
\newblock \bibinfo{title}{{WebArena}: A Realistic Web Environment for Building
  Autonomous Agents}.
\newblock \bibinfo{howpublished}{The Twelfth International Conference on
  Learning Representations}.
\newblock
\urldef\tempurl%
\url{https://openreview.net/forum?id=oKn9c6ytLx}
\showURL{%
\tempurl}


\bibitem[Zhu et~al\mbox{.}(2026)]%
        {zhu2026raffles}
\bibfield{author}{\bibinfo{person}{Chenyang Zhu}, \bibinfo{person}{Spencer
  Hong}, \bibinfo{person}{Jingyu Wu}, \bibinfo{person}{Kushal Chawla},
  \bibinfo{person}{Yuhui Tang}, \bibinfo{person}{Youbing Yin},
  \bibinfo{person}{Nathan Wolfe}, \bibinfo{person}{Erin Babinsky}, {and}
  \bibinfo{person}{Daben Liu}.} \bibinfo{year}{2026}\natexlab{}.
\newblock \showarticletitle{{RAFFLES}: Reasoning-based Attribution of Faults
  for {LLM} Systems}. In \bibinfo{booktitle}{\emph{Proceedings of the 19th
  Conference of the European Chapter of the Association for Computational
  Linguistics (Volume 1: Long Papers)}}. \bibinfo{publisher}{Association for
  Computational Linguistics}, \bibinfo{address}{Rabat, Morocco},
  \bibinfo{pages}{7659--7688}.
\newblock
\href{https://doi.org/10.18653/v1/2026.eacl-long.359}{doi:\nolinkurl{10.18653/v1/2026.eacl-long.359}}


\end{thebibliography}
\end{document}